\documentclass[10pt,conference]{IEEEtran}
\IEEEoverridecommandlockouts

\usepackage{cite}
\usepackage{hyperref}
\hypersetup{
colorlinks = true,
hidelinks,
linkcolor=black,
citecolor=black,
urlcolor=black
}
\usepackage{amsmath,amssymb}
\usepackage{graphicx}
\usepackage{stfloats}
\usepackage{xcolor}
\usepackage{url}

\usepackage{eso-pic}
\newcommand{\ieeenotice}{\AddToShipoutPictureBG*{\AtPageLowerLeft{\raisebox{8mm}{\makebox[\paperwidth]{\parbox{\textwidth}{\centering\scriptsize
\copyright~2027 IEEE. Personal use of this material is permitted. Permission from IEEE must be obtained for all other uses, in any current or future media, including reprinting/republishing this material for advertising or promotional purposes, creating new collective works, for resale or redistribution to servers or lists, or reuse of any copyrighted component of this work in other works.}}}}}}
\begin{document}
\ieeenotice

\title{From Requirements to Evidence: A Vision for Traceability and Provenance in Quantum Software}

\newcommand{\aff}[1]{\textsuperscript{#1}}
\author{
\IEEEauthorblockN{Jialong Li\aff{1,2,*}, Shaukat Ali\aff{3}, Paolo Arcaini\aff{3}, Muneera Bano\aff{4}, Daniela Damian\aff{5}, Jose Garcia-Alonso\aff{6},\\
Mohammad Reza Mousavi\aff{7}, Hironori Washizaki\aff{1}, Jianjun Zhao\aff{8}}
\IEEEauthorblockA{\aff{1}Waseda University, Japan\enspace \aff{2}The University of Osaka, Japan\enspace \aff{3}Simula Research Laboratory, Norway\enspace \aff{4}CSIRO, Australia\\
\aff{5}University of Victoria, Canada\enspace \aff{6}University of Extremadura, Spain\enspace \aff{7}King's College London, UK\enspace \aff{8}Kyushu University, Japan\\
\aff{*}Corresponding author: lijialong@fuji.waseda.jp}
}

\maketitle

\begin{abstract}
Traceability and provenance make explicit how software artifacts are produced and connected, which supports diagnosis, maintenance, and regulatory compliance. Quantum software needs them too, but its lifecycle poses new challenges: a requirement passes through several disciplines (e.g., domain experts and mathematical modelers) and through tools that encode problems and compile circuits for noisy devices. As a result, links between artifacts cross vocabularies or are not recorded by tools, and execution-based evidence is statistical and can become stale as devices drift. In this vision paper, we propose the quantum software trace chain, a conceptual model that connects requirements to evidence through (i) eight layers of artifacts (including mathematical formulations and compiled circuits) and (ii) four kinds of links classified by where they originate and how they can be captured. Building on the chain, we derive a seven-item research agenda that spans a shared foundation, provenance recording, traceability recovery, and use of the chain. We call on the software engineering and related communities to jointly build traceability and provenance into quantum software while its tools and practices are taking shape.
\end{abstract}


\section{Introduction and Motivation}
\label{sec:introduction}

Traceability follows the life of a requirement forward and backward through development~\cite{gotel1994analysis}, and provenance records the entities, activities, and agents (e.g., people and tools) involved in producing each artifact~\cite{w3c2013provdm}.
Together, they serve software engineering in two respects.
Organizationally, they make explicit how each artifact was produced and who is responsible for it, which is why certifying bodies require traceability for safety-critical systems~\cite{clelandhuang2014trends}.
Technically, they link changes and failures to the affected artifacts, so that traceability can make maintenance, testing, change management, and bug localization more efficient and improve software quality~\cite{mader2014benefit}.

Quantum software needs such lifecycle-wide traceability too, and the provenance it can build on: its lifecycle runs from requirements through a problem formulation and a quantum algorithm to circuits compiled and executed on noisy devices~\cite{murillo2025roadmap}.
When a quantum program does not meet a requirement, the cause may lie in any of these phases, from the formulation through the compilation to the state of the device.
Throughout this paper, we use quantum optimization programs as a running example, such as portfolio optimization under a budget limit.
In these programs, requirements become constraints in a combinatorial optimization problem, which is then encoded as a quadratic unconstrained binary optimization (QUBO) problem and solved with a gate-model algorithm such as the quantum approximate optimization algorithm (QAOA).

However, quantum software has characteristics that pose new challenges for traceability and provenance.
Organizationally, the quantum software lifecycle spans several disciplines~\cite{bano2026hcqse}: a requirement passes through domain experts, mathematical modelers, algorithm designers, and software engineers, whose backgrounds range from computer science to physics.
It is therefore harder for stakeholders to see how a requirement was interpreted and traded off along the way, because the links between the artifacts (i) cross vocabularies, (ii) are rarely recorded, to our knowledge, and (iii) are hard to recover with term-based approaches~\cite{rodriguez2021intermediate}.
Technically, quantum software artifacts are transformed by tools in many-to-many ways, and the circuits run on noisy devices, so their result distributions may change with the device state~\cite{dasgupta2024unreliable}.
This raises two technical challenges: (i) encoding tools and transpilers often do not record fine-grained derivation links, such as which constraints contribute to a QUBO coefficient or how input circuit regions contribute to the compiled circuit~\cite{qiskitpassmanager}, and (ii) evidence that a requirement holds can become stale although none of the developers' artifacts has changed.

Recent studies have made first attempts from different starting points.
From requirements, Yue et al.~\cite{yue2023qsre} map classical functional and extra-functional requirement categories to quantum software; Sep\'ulveda et al.~\cite{sepulveda2026} trace requirements down to components and configuration properties with a cross-level model-driven approach; and Almeida et al.~\cite{almeida2026} generate QUBO formulations from UML/OCL models.
From execution, Weder et al.~\cite{weder2021qprov} propose a provenance system that collects data on quantum circuits, hardware, compilation, and execution; Gamage et al.~\cite{gamage2025tracking} bring experiment tracking into quantum software development; and Stirbu and Meijer van de Griend~\cite{stirbu2026observing} automatically record the compiler passes, backend, and results of Qiskit as provenance.
However, these attempts remain fragmented, and each covers only a segment of the lifecycle and one aspect of a specific setting.

In earlier technologies, traceability and provenance were added only after their tools and practices had settled, and retrofitting them has proved costly.
In conventional software, links that were never recorded must be recovered afterward, which has made recovery a long-standing research problem~\cite{clelandhuang2014trends}; in artificial intelligence, regulation now demands traceability from systems already in use~\cite{eu2024aiact}.
Quantum software has not yet reached this point: its SDKs, compilers, and practices are still taking shape, so traceability and provenance can be built in while they form rather than retrofitted later.

In this paper, we therefore propose a vision for traceability and provenance in quantum software through two contributions.
First, we introduce the \emph{quantum software trace chain}, a conceptual model of the artifacts, agents, and links that lead from requirements to evidence (Section~\ref{sec:chain}).
Second, based on this chain, we derive a seven-item research agenda in four themes: laying a shared foundation, recording provenance, recovering traceability, and using the chain (Section~\ref{sec:agenda}).

\section{The Quantum Software Trace Chain: A Conceptual Model}
\label{sec:chain}

\begin{figure*}[t]
\centering
\includegraphics[width=\textwidth]{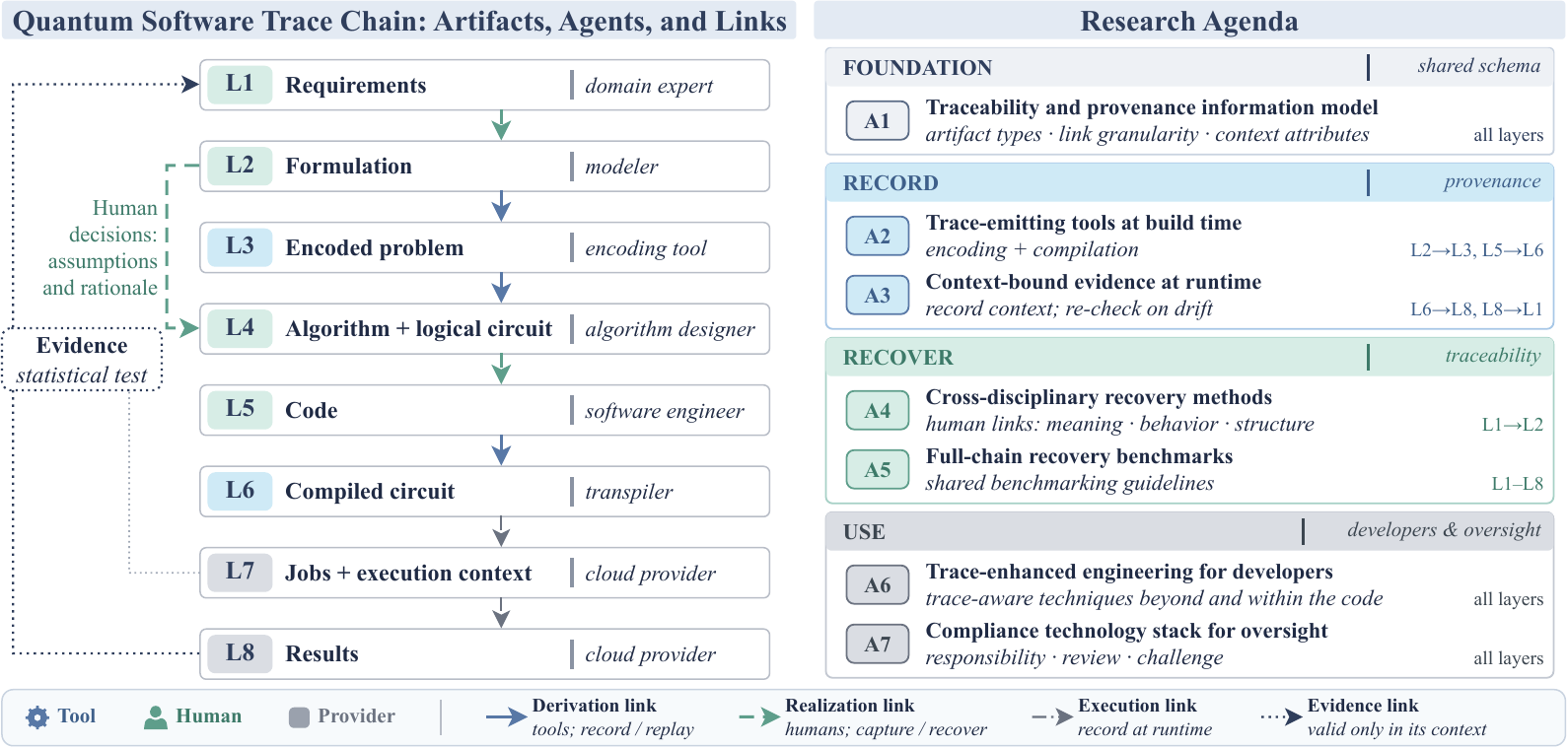}
\caption{The quantum software trace chain (left) and the research agenda with its items A1--A7 (right). Roles are illustrative and show only the primary agent of each layer; artifacts may be produced jointly and revised through collaboration.}
\label{fig:overview}
\end{figure*}

This section presents the quantum software trace chain, a conceptual model of the artifacts, agents, and links along the lifecycle of gate-model quantum software, from requirements to the evidence that they are met (Fig.~\ref{fig:overview}).
The chain consists of eight layers of artifacts with the agents that produce them (Section~\ref{sec:layers}) and four kinds of links between them, classified by origin (Section~\ref{sec:links}).
It specializes W3C PROV~\cite{w3c2013provdm}, a domain-independent model of entities, activities, and agents, by stating which artifacts and links matter in quantum software, how each link can be captured, and when evidence must be re-checked.
Recovery techniques from conventional software and experiment tracking from machine learning~\cite{gamage2025tracking} can be reused where links stay within text, code, or runs, but links that cross into mathematics, numeric encodings, or compiled circuits need new methods.

\subsection{Eight Layers of Artifacts and Their Agents}
\label{sec:layers}

The layers follow the quantum software lifecycle~\cite{murillo2025roadmap}, and the circuit, compilation, and execution layers (L4, L6, L7) match the data existing provenance systems collect~\cite{weder2021qprov, stirbu2026observing}.

\textit{L1: Requirements.}
They specify what the software must achieve and typically come from domain experts, users, and other affected stakeholders.
Besides functional requirements, such as the budget limit of the running example, they often include non-functional ones on quality and resources (A1).

\textit{L2: Formulation.}
It is the mathematical optimization model of the problem that a modeler derives from the requirements; it often exists only implicitly in modeling code rather than as a separate artifact.
In the QUBO example, it consists of the constraints, the objective, and, when the modeler sets them, the penalty weights.

\textit{L3: Encoded problem.}
Generated from the formulation by an encoding tool, it is the problem representation from which a quantum algorithm derives its input.
In QUBO, for instance, it is the QUBO matrix.
The encoding typically folds constraints into the objective as penalty terms; inequalities such as the budget limit first need slack variables.
A coefficient may therefore combine contributions from several constraints and the objective, and the matrix no longer records which ones.

\textit{L4: Algorithm and logical circuit.}
They result from the choices of an algorithm designer; the circuit is still hardware-independent.
In QUBO optimization with QAOA, these choices include the number of QAOA repetitions $p$ and the mixer.
To build the circuit, a library first converts the QUBO matrix into an equivalent Ising cost Hamiltonian; each nonzero linear term of this Hamiltonian then becomes a single-qubit rotation, and each nonzero coupling a two-qubit rotation, in every repetition.
For variational algorithms, a classical optimizer adjusts, at runtime, the parameters that set the angles of these rotations and of the mixer.

\textit{L5: Code.}
The host program, written by a software engineer, calls a library to build the circuits, submits the jobs, and, for variational algorithms, runs the classical optimization loop.

\textit{L6: Compiled circuit.}
It is the circuit that a transpiler produces for a specific device, preserving the ideal semantics of the logical circuit; on noisy hardware, however, the depth and routing it introduces affect the results.
In the QAOA example, routing inserts SWAP gates so that two-qubit rotations between qubits that are not adjacent on the device can be executed.

\textit{L7: Jobs and execution context.}
The jobs run on a backend managed by the cloud provider.
Their execution context includes the backend, its calibration, and the number of shots; it changes between runs, affects the results, and is only partly controlled by the developers. 
Queue waiting times and backend availability also shape this context, since they determine on which backend and under which calibration the jobs actually run.

\textit{L8: Results.}
These are the measured samples that the cloud provider's backend returns.
The requirements are checked against them, per sample or statistically over repeated runs.
In the QUBO example, each sample yields a candidate portfolio whose total cost can be checked against the budget requirement of L1.

\subsection{Four Kinds of Links}
\label{sec:links}

We distinguish four kinds of links by their origin, which determines how they can be captured.
Derivation and execution links, created by tools or at runtime, can be recorded as provenance when they arise~\cite{weder2021qprov, stirbu2026observing}; realization links, created by people, are costly to record and therefore mostly recovered as traceability~\cite{clelandhuang2014trends}; and evidence links close the chain by tying the results back to the requirements.

\textit{Derivation links.}
They originate in tool computations: from L2 to L3 by the encoding tool, from L3 to L4 by the algorithm library, and from L5 to L6 by the transpiler, which compiles the circuits that the code builds.
They are computed while the tool runs, so they can be recorded at that moment or recomputed later by instrumented replay.
Replay reruns the construction with the same inputs, tool versions, and random seeds (for the transpiler, also the same calibration data) and captures which inputs produce which outputs.

\textit{Realization links.}
They originate in human design decisions: from L1 to L2, from L2 to the design decisions in L4, and from L4 to hand-written code in L5.
Unlike most realization links in conventional software, which connect natural-language artifacts and code, these also cross into mathematics.
They can be recorded when decisions are made, along with the reasons and assumptions behind them, but doing so by hand is costly and rarely done.
In practice, therefore, tools must capture them during development or recover them afterward, with people reviewing and, where needed, correcting the links.
As generative AI increasingly writes code~\cite{groepler2025genius} and even designs circuits, more design decisions may be made without a person who can explain their rationale, making it even more important to capture them during development.

\textit{Execution links.}
They originate in running the compiled circuit on a backend and connect L6 to the jobs in L7 that ran it, to their execution context, and to the results in L8 that the backend returned.
They exist only at runtime and cannot be recomputed, so they are best recorded then.

\textit{Evidence links.}
They originate in statistical tests of the results against the requirements, connect the results in L8 to L1, and are valid only in the execution context in which the results were obtained.
Unlike evidence from most conventional tests, they support a requirement only statistically, and they can become stale when the device drifts~\cite{dasgupta2024unreliable}, although none of the developers' artifacts has changed.
They should therefore be recorded together with that context and re-checked when it changes and over time.

\section{Research Agenda}
\label{sec:agenda}

Building on the above link classification, we group the seven items into four themes (Fig.~\ref{fig:overview}): A1 provides a shared schema; A2 and A3 record provenance for links that originate in tools and executions; A4 and A5 address traceability recovery for links that originate in human decisions; and A6 and A7 put the chain to use.

\subsection{Foundation: A Shared Information Model}
\label{sec:foundation}

\textit{A1: Traceability and provenance information model.}
The artifacts of quantum software differ from those of conventional software in both concern and form.
Requirements, for example, often concern resources and quality rather than functionality, such as the number of qubits, the circuit depth, an error budget, or the number of shots, as the emerging field of quantum requirements engineering has begun to recognize~\cite{yue2023qsre}.
They are realized not only in code but also in backend selections, compiler options, and job configurations.
Formulations are mathematical, circuits are sequences of gates, execution contexts are records partly held by the provider, and results are statistical samples.
Existing traceability information models, in contrast, were designed for textual artifacts and code~\cite{mader2009tim}.
We therefore call for a shared information model for quantum software that defines these artifact types, the granularity of the links among them, and the context that evidence links must carry.

\subsection{Record: Provenance of Tools and Executions}
\label{sec:record}

\textit{A2: Trace-emitting tools at build time.}
Two build-time steps of the chain are performed by tools whose transformations are specific to quantum software: in the running example, encoding folds constraints into the objective as penalty terms, and compilation rewrites gates and remaps qubits to fit the device. These steps create derivation links needed for diagnosis, from constraints to coefficients and from input gates or circuit regions to resulting circuit operations; yet the tools we inspected do not keep them. For the encoding, PyQUBO, Qiskit Optimization, and dimod export coefficients without recording which constraint each serves. For the compilation, Qiskit attaches the chosen layout to the compiled circuit, but in its transpiler we found no built-in per-gate record of which input gates an output gate derives from~\cite{qiskitpassmanager}. Once these steps are done, the links cannot be read off their outputs: the relations from constraints to coefficients and between input and output circuit regions are many-to-many, gates may be merged or removed, and coefficients that cancel to zero leave no corresponding cost gates. In model-driven engineering, trace links typically connect model elements that remain identifiable; in QUBO encoding, however, one coefficient sums the contributions of several constraints, so a link must also state how much each contributes. We therefore call for building trace emission into the tools themselves in two complementary ways: (i) recording the many-to-many links directly, including these contributions, at a storage cost; and (ii) recording what instrumented replay needs (e.g., inputs, tool versions, and seeds), at a computation cost.

\textit{A3: Context-bound evidence at runtime.}
Whether a requirement holds can often only be estimated from repeated runs, and the outcome depends on a runtime context, such as the backend, its calibration, and the number of shots, that the developers only partly control.
In a simulation based on fifteen months of noise data from one device, the reliability of a five-qubit circuit varied between 41\% and 92\%~\cite{dasgupta2024unreliable}, and temporal drift alone changed the effect size of the same error-mitigation configuration on one device more than threefold~\cite{koster2026claim}.
In conventional software, evidence depends largely on artifacts, so traceability links it to them; for quantum software, evidence must extend further into its runtime context.
Yet even the same recorded context does not fix the outcome: results vary between runs, and noise drifts between calibrations.
To interpret evidence and cope with quantum characteristics such as device drift, we therefore call for context-bound evidence that records the runtime context and the confidence under which a requirement was found to hold, and that is re-checked over time.

\subsection{Recover: Traceability of Links from Human Decisions}
\label{sec:recover}

\textit{A4: Cross-disciplinary recovery methods.}
Realization links, chiefly from requirements to the formulation, originate in human decisions and are rarely explicit: penalty terms and weights are often spread over modeling code, notebooks, and configuration rather than kept in a separate formulation.
Recovering them is hard, because they cross disciplines and vocabularies: requirements speak of the application domain, formulations of binary variables and penalty weights, and circuits of qubit indices and gate names.
Existing recovery techniques that rely on shared terms (e.g., information-retrieval-based methods) thus lose their cues~\cite{rodriguez2021intermediate}.
We therefore call for cross-disciplinary methods that capture and recover these links.
First, during development, tools should capture links as modelers work, for instance by inviting them to name constraints after requirements, as the constraint labels of PyQUBO already permit; such names also leave cues for later recovery.
Second, after development, we advocate designing approaches that recover the remaining links by exploiting cues beyond vocabulary, such as meaning (e.g., LLM-based constraint generation), behavior (e.g., penalty-term ablation or actual causality analysis), and structure (e.g., consistency with A2's derivation links).
Third, review is where the disciplines meet: only domain experts and modelers, together with affected stakeholders where relevant, can judge whether a constraint captures what a requirement intends.
Therefore, tools should present candidate links to all of them in a form each can understand (e.g., formulations annotated in plain language) and support informed and efficient review.

\textit{A5: Full-chain recovery benchmarks.}
Benchmarks and data sets have played a central role in traceability research, allowing researchers to compare recovery techniques on common ground.
Existing traceability data sets, however, often have three limitations: (i) links mined after development may leave ground truth incomplete (in six projects, only about 60\% of commits were linked to issues~\cite{rath2018wild}); (ii) artifact types and ground-truth construction vary across data sets, limiting comparability~\cite{zogaan2017datasets}; and (iii) ground-truth construction is poorly documented or unavailable~\cite{dekhtyar2018kdd}.
Quantum software already has benchmarks of circuits, real bugs~\cite{zhao2021bugs4q}, and mutants~\cite{mutants}, but, to our knowledge, none of them includes ground-truth trace links.
We therefore call for shared guidelines for building full-chain quantum software benchmarks before recovery techniques proliferate, to foster the sound development of these techniques.
Such guidelines should, for instance, require each benchmark to state which layers of the chain it covers and how its ground-truth links were obtained (e.g., derived by tools or reviewed by experts).

\subsection{Use: Trace-Enhanced Engineering and Compliance}
\label{sec:use}

\textit{A6: Trace-enhanced engineering for developers.}
In conventional software, trace links enhance many software engineering activities, including maintenance, testing, change management, and bug localization~\cite{mader2014benefit}. Quantum software needs these activities, but its changes and failures can arise beyond the code~\cite{bensoussan2026taxonomy}. Existing techniques often focus on code or circuits without explicitly linking them to other lifecycle artifacts, and even at the code level they struggle with quantum-specific faults: the best LLM in a recent study fully repaired only 3.82\% of quantum-specific bugs against 8.51\% of classical ones~\cite{shi2026quantumbugs}. We therefore call for trace-aware techniques that build on the proposed trace chain to support these activities both beyond and within the code. Beyond the code, they can guide checks of constraints, penalty weights, compiled circuits, and execution contexts when results are unexpected. Within the code, they can link code to related requirements and circuit operations to guide testing and automated repair.

\textit{A7: Compliance technology stack for oversight.}
Quantum software is expected to be among the first adopted in high-assurance domains such as finance and healthcare, because their hard optimization and simulation problems (e.g., portfolio optimization and molecular simulation) are among the most promising targets of quantum algorithms~\cite{herman2023finance}.
Regulation of high-assurance software, however, often requires traceability: in healthcare, for instance, IEC 62304 requires medical device software to trace its requirements to their tests and risk controls~\cite{iec62304}.
In finance, BCBS 239 expects banks to trace risk data from its sources to their reports, which remains a challenge for banks to implement.
If quantum software becomes a component of systems in these domains, similar obligations may reach it.
Building on A1 to A6, we therefore further call for a compliance technology stack that meets such obligations from the start.
In such a stack, provenance records serve as audit evidence of how each artifact was produced, and the chain extends to the organizational level, linking each decision to the roles responsible for it and to those who review and can challenge it.

\section{Conclusion}
\label{sec:conclusion}
Quantum software needs traceability and provenance.
They help developers find the cause of a violated requirement, such as a penalty weight, the compiled circuit, or the execution context, and show auditors under which conditions a requirement was met.
Yet trace links in quantum software are easily lost and hard to recover, because its lifecycle spans more disciplines and tools than that of conventional software and ends on noisy devices.
To address this, we propose a vision comprising the quantum software trace chain, which connects requirements to evidence, and a seven-item research agenda built on the chain.
We call on the quantum software engineering community and related communities to jointly build traceability and provenance into quantum software while its tools and practices are still taking shape, thereby fostering the responsible development and application of the entire field.

\section*{Acknowledgment}
We thank the participants of NII Shonan Meeting No.~248 for the valuable discussions that inspired this work~\cite{shonan248}.

\end{document}